\documentclass[ %
 reprint,
preprintnumbers,
nofootinbib,
 amsmath,amssymb,
 aps,
]{revtex4-2}

\usepackage{graphicx}% Include figure files
\usepackage{dcolumn}% Align table columns on decimal point
\usepackage{bm}% bold math
\usepackage[dvipsnames]{xcolor}
\usepackage{tikz}
\usetikzlibrary{arrows.meta, positioning, calc}
\usepackage[colorlinks=true,allcolors=ForestGreen]{hyperref}% clickable references
\newcommand{\TS}{F}

\newcommand{\Tw}{\TS}% twisted state in the example processes
\begin{document}
\preprint{IPPP/26/97}

\title{No baryogenesis from Callan--Rubakov processes in the Standard Model}% Force line breaks with \\

\author{Rodrigo Alonso}
\author{Despoina Dimakou}
\author{Valentin V. Khoze}
\affiliation{\vspace{2.5mm}Institute for Particle Physics Phenomenology, Department of Physics, Durham University, Durham DH1 3LE, U.K.}

\begin{abstract}
\noindent We investigate whether the observed baryon asymmetry of the universe could be produced by $(B+L)$-violating processes catalysed by magnetic monopoles in the Standard Model (SM). In the presence of $CP$-violating $\theta$ parameters, in particular, the often overlooked and unconstrained $\theta_{\textrm{em}}$ of the QED sector, monopoles acquire an electric charge and become dyons. Their interactions with SM fermions then include a Coulomb potential that is repulsive or attractive depending on the fermion's electric charge. As a result, dyons scattering off fermions in the primordial plasma catalyse $C$- and $CP$-non-conserving baryon-number-violating processes, satisfying two of the three Sakharov conditions for generating a baryon asymmetry. We show, however, that in the absence of a mechanism for a substantial departure from thermal equilibrium after the electroweak crossover, dyon catalysis cannot generate the observed baryon asymmetry of the universe for any allowed abundance of monopoles.
\end{abstract}

\maketitle

%\tableofcontents

\section{\label{sec:level1}Introduction}

    The asymmetry between matter and antimatter in the universe stands as one of the outstanding questions in particle physics and cosmology. The generation of this asymmetry could have occurred in the early universe in which case there are three Sakharov conditions~\cite{Sakharov:1967dj} that all mechanisms must satisfy: \textit{(i)} baryon number violation, \textit{(ii)} $C$ and $CP$ violation, \textit{(iii)} departure from thermal equilibrium.

At a formal level all three conditions are met in the Standard Model (SM) of particle physics. Baryon number is an anomalous symmetry and is violated by non-perturbative processes; $C$ and $P$ are violated by the chiral nature of the weak interactions, and $CP$ by complex couplings, and the expansion of the universe drives a massive species out of equilibrium once the temperature of the plasma drops below its mass. Meeting the conditions is, however, only a prerequisite. Generating an asymmetry of the observed size is a quantitative question, and one that the SM fails to answer positively.

    The asymmetry can be produced by extended models that contain new sources of $CP$ and $B$ violation and new particles which, when out of equilibrium, produce the asymmetry~\cite{Yoshimura:1978ex,Weinberg:1979bt,Fukugita:1986hr}. The out-of-equilibrium condition can be met instead by a first-order phase transition~\cite{Kuzmin:1985mm}.

    In this work another possibility is explored in which the source of $CP$ violation is provided by $\theta_{\rm em}$ -- the often overlooked SM $\theta$-parameter of the QED sector, which has no observable effect in the absence of magnetic monopoles and is therefore not constrained by experiment. Baryon number violation is provided by SM fermions scattering on magnetic monopoles, or dyons, which is at the heart of the Callan--Rubakov monopole catalysis effect~\cite{Rubakov:1981rg,Rubakov:1982fp,Callan:1982ah,Callan:1982au,Callan:1982ac}.

    A monopole in a theory with a $\theta$-angle carries an electric charge~\cite{Witten:1979ey}, which in the presence of massive charged fermions resides in the polarisation of the fermion vacuum around it~\cite{Yamagishi:1982wp}. Fermions and anti-fermions scattering on the resulting dyon then experience opposite Coulomb potentials, which makes the rates of the baryon-number-violating processes different for particles and \mbox{antiparticles}.

    A mechanism of this type was proposed in~\cite{Brennan:2024sth}, using the minimal monopole of the $SU(5)$ grand unified theory (GUT) and the $\theta$-angle of the unified theory, which is bounded by the neutron electric dipole moment, $\theta\lesssim10^{-10}$. Our set-up differs in two respects. First, the angle that we consider is $\theta_{\rm em}$, which is not constrained by that bound and can be of order $\pi$. Second, the reactions considered in~\cite{Brennan:2024sth} have two fermions in the initial state, while ours are initiated by a single fermion scattering on the dyon. Our conclusion regarding successful baryogenesis is at odds with that of~\cite{Brennan:2024sth}. We argue in section~\ref{sec:estimate} that, despite the differences listed above, our negative result applies to the set-up in~\cite{Brennan:2024sth} as well.

    In this paper, we examine whether this mechanism can account for the observed baryon asymmetry. We find that the first two Sakharov conditions are indeed met: baryon number is violated with a unitarity-saturating cross-section, and $C$ and $CP$ are violated by the combination of the weak interactions and $\theta_{\rm em}$. The third condition is not met to a sufficient degree. The SM fermions that scatter on the dyons remain close to thermal equilibrium, and the generated asymmetry is bounded by the monopole abundance, which is many orders of magnitude too small.

    The paper is organised as follows. In section~\ref{sec:sakharov} we review fermion scattering on a dyon and identify how each of the Sakharov conditions is realised: baryon-number violation in section~\ref{sec:Bviol}, $CP$ violation from the Coulomb potential of the dyon in section~\ref{sec:CPviol}, the role of $C$ violation in section~\ref{sec:Cviol}, and the cancellation of the asymmetry in equilibrium in section~\ref{sec:equil}. Section~\ref{sec:estimate} contains the estimate of the asymmetry, and section~\ref{sec:concl} our conclusions.

\section{Meeting the Sakharov conditions}\label{sec:sakharov}

In order to explore the generation of a baryon asymmetry via dyon catalysis, we review scattering theory in a dyon background, developing it where necessary, and revisit Boltzmann's equation for this scattering. The emphasis is on identifying when and how the Sakharov conditions are met.

\subsection{Fermions in a dyon background}\label{sec:fermions}

Consider the background gauge field sourced by a dyon
\begin{align}
        A_\mu &dx^\mu=V(r)dt+\frac{g_M}{2}(\cos\vartheta-1) d\phi,
\end{align}
with magnetic flux and electric Coulomb potential
\begin{equation}
     \int d\Sigma \cdot B=2\pi g_M\,,\qquad V(r)=\frac{\alpha\,q_MQ_{\rm em}}{r}.\label{eq:V}
\end{equation}
Here $V(r)$ is the potential energy of the fermion in the electric field of the dyon, $g_M$ is the monopole magnetic charge, $Q_{\rm em}$ is the electric charge of the fermion, $\alpha=e^2/4\pi$ is the fine-structure constant, and $q_M$ is the electric charge acquired by the monopole from the $\theta$-parameter of the QED sector; we write $\theta\equiv\theta_{\rm em}$ in what follows,
\begin{equation}
    q_M=-\frac{\theta g_M}{2\pi}\,,\qquad
    \mathcal L\supset \frac{\theta e^2}{16\pi^2}F_{\mu\nu}\tilde F^{\mu\nu},\label{eq:Witten}
\end{equation}
where $\tilde F^{\mu\nu}=\varepsilon^{\mu\nu\rho\sigma} F_{\rho\sigma}/2$. The global group of the Standard Model, $SU(3)\times SU(2)\times U(1)/Z_p, (p=1,2,3,6)$ together with the minimum quantum of $U(1)$ charge determine the periodicity of $\theta$, see~\cite{Alonso:2026vnr}, but even for the largest range one has $|\theta|\le\pi$ and the smallness of $\alpha$ allows for a perturbative expansion.

We treat the electric charge of the dyon as point-like. In the presence of massive charged fermions the charge is distributed over a cloud around the monopole~\cite{Yamagishi:1982wp,Grossman:1983yf}, which weakens the potential at short distances. The point-like approximation is therefore expected to overestimate the effect of the charge on the scattering.

The fermion couples to the magnetic field of the monopole with a charge $Q$, such that $Qg_M$ is an integer; for the minimal SM monopole $Q$ is given in Eq.~\eqref{eq:G6M1} below. For the general case we should think of $Q$ as an element of the Lie algebra of our gauge group as is $g_M Q$, while the relation between charge and $\theta$ angle for a non-abelian group changes by a negative factor, see~\cite{Witten:1979ey,Alonso:2026vnr}.

The decomposition of a spin-1/2 fermion field into total angular momentum eigenstates in the presence of a monopole is modified with respect to the vacuum case since, in addition to the ordinary orbital angular momentum $\vec L$ with $\vec p\to \vec p-Q\vec A$ where $(\vec A)^i=-A_i$, a radial component is present for a total angular momentum of
\begin{align}
    \vec J=\vec r\wedge (\vec p-Q\vec A)-\frac{Qg_M}{2}\hat r+\frac{\vec \sigma}{2},\label{eq:J}
\end{align}
where $\hat r=\vec r/r$, $\vec\sigma/2$ is the fermion intrinsic spin with $\vec\sigma$ the Pauli matrices and the $z$ component
\begin{align}
    J_z=-i\partial_\phi-\frac{Qg_M}{2}+\frac{\sigma_3}{2}.
\end{align}
The decomposition in total angular momentum eigenstates, having identified $J$ as above is straightforward~\cite{Kazama:1976fm} yet here the relevant effects are only in the zero modes, i.e. the lowest partial wave, with $J=0$, which we also refer to as the $s$-wave.

Consider first a left-handed (LH) fermion
\begin{align}
    S=\int d^4x\, \psi_L^\dagger \bar\sigma^\mu iD_\mu\psi_L,\label{eq:SLH}
\end{align}
with $\bar\sigma^\mu=(1,-\vec\sigma)$. The relevant effect will be constrained to the zero mode sector for which one writes an ansatz
\begin{align}\label{eq:ansatzLH}
\psi_L=&\chi_s(\Omega) \frac{f_s(r,t)}{\sqrt{4\pi} \,r},
\end{align}
with $s=\pm$, $\hat r\cdot\vec\sigma \chi_{\pm}=\pm\chi_\pm$, and $\chi^\dagger_{s}\chi_{s'}=\delta_{ss'}$; the requirement of vanishing total angular momentum, $\vec J\,\psi_L=0$, selects one of the two values of $s$, as shown below. The current reads
\begin{align}
    \mathcal J^\mu=&\psi_L^\dagger Q \bar\sigma^\mu\psi_L,
\end{align}
while the flux of charge at distance $r$, for a particle solution
    \begin{align}
        \int_{S^2} d\Sigma \cdot \vec{\mathcal{J}}(\psi)&=  Q\left(|f_-|^2-|f_+|^2\right), \label{eq:Flux}
\end{align}
i.e. an infalling or outgoing particle with charge $Q$ with $f^2$ having units of inverse time. Whether the three terms in Eq.~\eqref{eq:J} can add up to a zero mode does depend on $Qg_M$; this is reflected in Dirac's equation, $i\bar\sigma^\mu D_\mu\psi_L=0$, which one can decompose in the $\chi_s$ basis as
    \begin{align}\label{eq:Weyl1}
        i( D_t-\partial_r)f_{+}(r,t)+\frac{i\cos\vartheta}{r \sin\vartheta}\left(1-Qg_M\right)f_-(r,t)&=0, \\
        i( D_t+\partial_r)f_{-}(r,t)+\frac{i\cos\vartheta}{r \sin\vartheta}\left(1+Qg_M\right)f_+(r,t)&=0.\label{eq:Weyl2}
    \end{align}
The angle-dependent terms signal that $\chi_+$ and $\chi_-$ are not both states with $J=0$. In the lowest partial wave there is a single angular state, which is an eigenstate of $\hat r\cdot\vec\sigma$ with eigenvalue $\mathrm{sgn}(Qg_M)$~\cite{Kazama:1976fm,Hamada:2022eiv}. For $Qg_M=1$ the ansatz~\eqref{eq:ansatzLH} therefore contains $f_+$ alone and Eq.~\eqref{eq:Weyl1}, which is then angle-independent, is its radial equation. For $Qg_M=-1$ the roles of $f_\pm$ are reversed. Each of these cases has either an incoming or outgoing state as both evidenced by the current in Eq.~\eqref{eq:Flux} and the wave solution for zero potential, $V=0$, of $f_\pm(r\pm t)$. For the antiparticle we note that the wave equation is still the same so the in/out character is retained. These results are summarised as\footnote{In our notation $\bar\psi_R$ denotes a right-handed spinor obtained by taking an antiparticle of the left-handed spinor, $\bar\psi_R := (\overline{ \psi_L})_R$, and similarly $\bar\psi_L := (\overline{\psi_R})_L$.}
    \begin{align}
        \textrm{LH}&& Qg_M&=1 && \psi_L, \bar\psi_R\,\textrm{incoming},\\
        \textrm{LH}& &Qg_M&=-1 && \psi_L, \bar\psi_R\,\textrm{outgoing},
    \end{align}
    while any other value of $Qg_M$ will not yield a zero mode.

This is the case for massless fermions which we take to be a good approximation close to the dyon. The right-handed (RH) case follows the same steps with $\bar\sigma^\mu\to\sigma^\mu=\bar\sigma_\mu$ and leads to
    \begin{align}
        \textrm{RH}&& Qg_M&=1 && \psi_R, \bar\psi_L\,\textrm{outgoing},\\
        \textrm{RH}& &Qg_M&=-1 && \psi_R, \bar\psi_L\,\textrm{incoming}.
    \end{align}

\subsection{B violation}\label{sec:Bviol}
    An anomalous global symmetry will be broken by the very spectrum of particles that a dyon allows as incoming or outgoing. Such a symmetry is broken by non-perturbative effects in any gauge theory; the special property of dyon/monopole catalysis~\cite{Rubakov:1988aq} is that the effect is large, with a cross-section that saturates the unitarity bound in the lowest partial wave~\cite{Kazama:1976fm,Rubakov:1982fp,Callan:1982ac} and is not suppressed by a semiclassical exponent or by inverse powers of the monopole mass. This can be understood from the fact that $Qg_M=\pm1$ and there is no small coupling to expand on. Therefore dyon scattering is the ideal scenario to maximise the violation of global symmetries in the SM without the need for extra breaking as is the case in other baryogenesis alternatives.

   In order to make the violation of global anomalous symmetries concrete, consider the smallest magnetic-flux monopole, which occurs if the SM gauge group is $SU(3)_c\times SU(2)_L\times U(1)_Y/Z_6$, with
\begin{align}
    g_M Q=Q_Y+\frac{1}{3}\tilde \lambda_{8}+\frac12\tilde T_{3L}, \label{eq:G6M1}
\end{align}
where, in the fundamental $\tilde T_{3L}=$Diag$(1,-1)$,  $\tilde \lambda_{8}=$Diag$(1,1,-2)$, while the hypercharge of a LH quark doublet is in our convention $Q_Yq_L=(1/6) q_L$. In terms of the electric charge, $g_MQ=Q_{\rm em}+\tfrac13\tilde\lambda_8$, so that the LH and RH components of each fermion have the same value of $Qg_M$: the couplings of the fermions to the monopole are vector-like, and the monopole is compatible with electroweak symmetry breaking (EWSB).
The charge $g_MQ$ is therefore defined on all SM particles and one can list $\pm$ eigenvalues and their chiralities to obtain the in/out spectrum given in Table~\ref{tab:1}. The remaining fermions, $\nu$, $u^3$ and $d^{1,2}$, have $Qg_M=0$ and do not take part.

\begin{table}[h]
    \centering
    \renewcommand{\arraystretch}{1.25}
    \begin{tabular}{c@{\quad}c|c@{\quad}c}
        \multicolumn{2}{c|}{\ Incoming\ } & \multicolumn{2}{c}{\ Outgoing\ } \\ \hline
        $e_R$ & $\bar e_L$ & $e_L$ & $\bar e_R$\\
        $u_L^{1,2}$ & $\bar u_R^{1,2}$ & $u_R^{1,2}$ & $\bar u_L^{1,2}$\\
        $d_R^{3}$ & $\bar d_L^{3}$ & $d_L^{3}$ & $\bar d_R^{3}$
    \end{tabular}
    \caption{Incoming and outgoing $s$-wave fermions for the minimal monopole in the SM, in the notation of~\cite{Khoze:2024hlb}. Each row is one Dirac flavour; upper indices are colours.}
    \label{tab:1}
\end{table}

For a single fermion scattering on the minimal monopole, which we denote by $M$, in the lowest partial wave, the baryon-number-violating monopole-catalysed processes are of the type
\begin{equation}
u_L^{\,1}+M\to\Tw+M\,,\quad \Tw=\tfrac12\big[u_R^{\,1}\,\bar u_L^{\,2}\,\bar d_R^{\,3}\,\bar e_R\big].
\label{eq:proc1}
\end{equation}
Here we took the incoming fermion to be a left-handed up-quark. The outgoing state $\Tw$ lives in the twisted sector of the Hilbert space in the strictly massless theory~\cite{Maldacena:1995pq,vanBeest:2023dbu,vanBeest:2023mbs,Loladze:2025jsq,Khoze:2023kiu,Cordova:2026dtw,Khoze:2026ueo,Tong:2026apr,Geng:2026qhl}. It carries half-integer fermion number in every flavour, so that $\Delta B=\Delta L=-1/2$ in~\eqref{eq:proc1}, and it is produced with the unitarity-saturating cross-section $\sigma=\pi/p^2$ with $p=|\vec p|$. When SM mass scales are taken into account, the twisted state decays at distances $r\gtrsim 1/m_{SM}$, where $m_{SM}$ stands for these scales, into ordinary fermion states with integer fermion numbers, as explained in Ref.~\cite{Khoze:2026ueo}: either into the baryon-number-preserving helicity-flipped state, here $u_R^1$, or into a baryon-number-violating state with $\Delta B=\Delta L=-1$, here $\bar u_L^{\,2}\,\bar d_R^{\,3}\,\bar e_R$. The two channels have energy-dependent branching ratios, which are equal at energies well above the SM mass scales. What will be relevant for the present paper is that the outgoing state $\Tw$ emerging from the monopole core is a new state, distinct from  the incoming fermion $u_L$ or its helicity-flipped partner $u_R$.
For the process generated by the $\bar u_R$ anti-quark, we have
\begin{equation}
\bar u_R^{\,1}+M\to\bar\Tw+M\,,\quad \bar\Tw=\tfrac12\big[\bar u_L^{\,1} \,u_R^{\,2}\,d_L^{\,3}\,e_L\big].
\label{eq:proc2}
\end{equation}

For a generic Callan--Rubakov scattering process of a single SM fermion $\psi$ on a dyon $M_{g_M,q_M}$ with charges $g_M,q_M$, which we abbreviate to $M$ when the charges are not needed, we will write
 \begin{equation}\label{eq:prim}
        \psi_L+M_{g_M,q_M}\to \TS+M_{g_M,q_M},
    \end{equation}
where $\TS$ denotes the outgoing state described above, and $\TS_{CP}=\bar\TS$ in the notation of~\eqref{eq:proc2}. We denote by $\Delta B\equiv B(\TS)-B(\psi_L)$ the change in baryon number in~\eqref{eq:prim}; $\Delta B=-1/2$ for the particles in Table~\ref{tab:1} and $+1/2$ for the antiparticles. For definiteness we take $Qg_M=1$, for which the incoming component is left-handed; the case $Qg_M=-1$ follows with $L\leftrightarrow R$.
 Let us note here that we focus on baryon number violation but given the source of its breaking is the very SM there is an equal amount of $L$ violation in our set-up given $B-L$ is conserved.

In this section we have used a particular (minimal) monopole to illustrate the effect. The same general features should persist for the monopoles with other magnetic fluxes that participate in Callan--Rubakov scattering leading to baryon-number violation~\cite{Khoze:2024hlb}. These monopoles were studied in~\cite{Alonso:2025rkk} for the SM gauge groups $SU(3)\times SU(2)\times U(1)/Z_p$ with $p=1,2,3,6$.

\subsection{CP  violation}\label{sec:CPviol}

Next onto the violation of discrete symmetries. Strictly speaking, the $CP$ conjugate of the process~\eqref{eq:prim} is
    \begin{align}
        \bar\psi_R+M_{g_M,-q_M}\to \TS_{CP}+M_{g_M,-q_M},\label{eq:nonex}
    \end{align}
    which simply does not exist for generic $\theta$, since as Eq.~\eqref{eq:Witten} shows such a dyon is not in the allowed spectrum. Note however one does always have the $CPT$ conjugate
    \begin{align}
        \TS_{CP}+M_{-g_M,-q_M} \to \bar\psi_R +M_{-g_M,-q_M},
    \end{align}
    which is a possible process and has the same amplitude as~\eqref{eq:prim}, being the $CPT$ conjugate. It is the reverse reaction on the anti-dyon, and it has the same change in baryon number $B(\bar\psi_R)-B(\TS_{CP})=\Delta B$ as the process in Eq.~\eqref{eq:prim}.

    While the absence of the process in Eq.~\eqref{eq:nonex} formally means maximal $CP$ violation (in the same sense in which $SU(2)_L$ violates $P$ maximally), in practice we are interested in  $CP$ violation in the fermion sector only, i.e.
    \begin{align}
        \bar\psi_R+M_{g_M,q_M}\to \TS_{CP}+M_{g_M,q_M},
    \end{align}
    is a process both allowed and with a change in baryon number of $B(\TS_{CP})-B(\bar\psi_R)=-\Delta B$, the opposite of Eq.~\eqref{eq:prim}.
    For a net effect one needs a difference between the particle and antiparticle scattering.

    Electromagnetic interactions do provide a difference between the two given the fermions have opposite charge but that of the dyon is the same. One could argue that perturbative corrections would then be $\pm\alpha q_M Q_{\rm em}$ to estimate the effect, yet here we will first obtain the exact effect of the Coulomb potential and then expand it.

    The Dirac equation for a fermion in a dyon background involves a potential which is indeed the opposite for particles and antiparticles. Taking a LH, charge $g_MQ=1$ fermion, we describe the energy $E$ particle solution as $f=e^{-iEt}\hat f(r)$ and antiparticle as $f=e^{iEt}\hat f(r)$ so that
    \begin{align}
        \textrm{for}\ \psi:&&       (E-V(r)-i\partial_r)f&=0,\\
        \textrm{for}\ \bar\psi:&&  (-E-V(r)-i\partial_r)f&=0,
    \end{align}
    with solutions
    \begin{align}
        f&\,=\,c_{\textrm{in}}\, e^{\mp iE(t+r)+i \int dr V(r)}.
    \end{align}
    The antiparticle wavefunction is the complex conjugate of the negative-energy solution; it has the Coulomb phase $e^{-i\int dr\,V}$ and satisfies the equation for $\psi$ with $V\to-V$, so that particles and antiparticles see opposite potentials.
    This different phase, however, has no effect on the flux in Eq.~\eqref{eq:Flux} which in both cases, normalised to the charge, is $|c_{\textrm{in}}|^2$; this is a reflection of the fact that for this LH fermion one has only infalling solutions. For the intuition of a positive potential reflecting particles back one needs outgoing solutions, i.e. the opposite chirality fermion with the same charge, but further for the two to be connected by a mass term. The transparency of a potential for particles whose mass can be neglected was first studied in the so-called Klein paradox~\cite{Holstein98} of which we see an example here.

 Let us therefore add mass to the theory. As noted below Eq.~\eqref{eq:G6M1}, the couplings of the fermions to the monopole are vector-like. We have used a chiral rotation to make the mass real, so that $\theta_{\rm em}$ denotes the physical, rotation-invariant angle,
\begin{align}
    S=\int d^4x\,\bar\psi ( i\gamma_\mu D^\mu-m)\psi.
\end{align}

 The mass term in Dirac's equation does itself respect the factorised form and the selection of $\chi_s$ goes as before, so here our ansatz for a fermion $\psi$ with $Qg_M=1$ reads
 \begin{equation}
     \psi_L= \frac{\chi_+ e^{-iEt}\hat f_L(r)}{\sqrt{4\pi}\,r}\,,\qquad
     \psi_R= \frac{\chi_+ e^{-iEt}\hat f_R(r)}{\sqrt{4\pi}\,r},\label{eq:ansatzM}
 \end{equation}
 and leads to
 \begin{align}
     (E-V(r)-i\partial_r)\hat f_L=&\,m\hat f_R,\label{eq:radL}\\
     (E-V(r)+i\partial_r)\hat f_R=&\,m\hat f_L,\label{eq:radR}
 \end{align}
which gives a charge flux
 \begin{align}
        \int_{S^2} d\Sigma \cdot \vec{\mathcal J}(\psi)&=  Q\left(|\hat f_R|^2-|\hat f_L|^2\right).
\end{align}
The asymptotic solutions are obtained at large $r$ where the potential vanishes, up to Coulomb phases,
\begin{align}
    \left(
    \begin{array}{c}
         \hat f_L  \\
         \hat f_R
    \end{array}
    \right)\to& \frac{c_{\textrm{in}}e^{-ipr}}{\sqrt{2}}\left(
    \begin{array}{c}
         \sqrt{1+v}  \\
         \sqrt{1-v}
    \end{array}
    \right)\nonumber\\&+\frac{c_{\textrm{out}}e^{ipr}}{\sqrt{2}}\left(
    \begin{array}{c}
         \sqrt{1-v}  \\
         \sqrt{1+v}
    \end{array}
    \right),\label{eq:asym}
\end{align}
with $c_{\textrm{in/out}}$ the amplitudes of the incoming/outgoing waves, $v$ the velocity and $p=Ev$ the momentum. This asymptotic form can be used to fix the two integration constants of the full solution as
\begin{align}
    \hat f_L=&\,\frac{\eta}{\sqrt2} \left(v_-\left[{}_1\hat F_1+ \gamma\,\hat U \right]c_{\textrm{out}}+v_+\hat U\,c_{\textrm{in}}\right), \nonumber\\
    \hat f_R=&\,\frac{\eta^*}{\sqrt2}\left(v_+\hat U^*c_{\textrm{out}} +v_-\left[{}_1\hat F_1^*+\gamma^*\hat U^* \right]c_{\textrm{in}}\right),\label{eq:fullsol}
\end{align}
where $v_\pm=\sqrt{1\pm v}$, $\kappa\equiv q_MQ_{\rm em}\alpha$ is the Coulomb parameter, and
\begin{align}
    \eta=&\, 2ipr\,e^{-ipr-\kappa[i\log (2pr)-\pi (1+v)/2v]},\nonumber\\
    {}_1\hat F_1=&\,e^{-\kappa\pi/v}\,\frac{\Gamma(\nu)}{\Gamma(b)}\;{}_1F_1(\nu;b;2ipr),\nonumber\\
    \hat U=&\,U(\nu,b,2ipr)\,,\qquad \gamma=e^{\kappa\pi}\,\frac{\Gamma(\nu)}{\Gamma(b-\nu)},\label{eq:hyper}
\end{align}
with $\nu=1-i\kappa(1+v)/v$ and $b=2-2i\kappa$, and with ${}_1F_1$ and $U$ the confluent hypergeometric functions of the first and second kind.
This solution describes the reflection caused by the Coulomb barrier (or well), i.e. the part of the incoming flux that does not get catalysed. The reflection coefficient $\mathcal R$ is the ratio of the outgoing to the incoming flux,
\begin{align}
    \mathcal R\equiv \left|\frac{c_{\textrm{out}}}{c_\textrm{in}}\right|^2.
\end{align}
It only remains to specify the boundary conditions at $r=0$ that will determine this ratio.
Here, in view of Eq.~\eqref{eq:prim} we assume that at the core, it is the LH projection of the fermion that gets catalysed into $\TS$ while the RH is reflected. That is to say that at the origin, for this solution, there is no loss of RH fermions and the RH current $\propto |\hat f_R|^2$ vanishes, i.e. our boundary condition reads\footnote{This condition is a single-particle model of the twisted channel. In the massless theory the outgoing state $\TS$ itself contains half a unit of $\psi_R$, the $u_R^1$ in Eq.~\eqref{eq:proc1}, so that the statement that the core emits nothing in the RH channel is not derived. The condition reproduces the correct behaviour at high energy, but the result $\mathcal T_0\simeq2v$ found below at low velocity should be regarded as model dependent. To fully specify a solution one also needs to impose a $\theta$-dependent boundary condition~\cite{Yamagishi:1982wp,Grossman:1983yf} on the phase of $f_L$, but our reflection coefficient is independent of both this and Coulomb's phase, $e^{i\kappa \log 2pr}$.}
\begin{align}
    \hat f_R(0)=0.
\end{align}
At the origin $\eta\,{}_1\hat F_1$ vanishes while $\eta\,\hat U$ does not, so that the boundary condition gives $c_{\textrm{out}}/c_{\textrm{in}}=-\gamma^*v_-/v_+$ and $\mathcal R=|\gamma|^2(1-v)/(1+v)$. With $|\Gamma(1+ix)|^2=\pi x/\sinh\pi x$ this leads to the reflection and transmission coefficients
\begin{align}
    \mathcal R=e^{2\pi \kappa}\, \frac{\sinh(\pi \kappa[1-v]/v)}{\sinh(\pi \kappa[1+v]/v)}\,,\qquad \mathcal T=1-\mathcal R.\label{eq:R}
\end{align}
At $q_M=0$ the reflection coefficient does not vanish, $\mathcal R_0=(1-v)/(1+v)$ and $\mathcal T_0=2v/(1+v)$. This reflection is caused by the fermion mass and not by the Coulomb potential: the incoming massive wave has a right-handed component, which is not absorbed at the core and returns as an ordinary outgoing fermion with $\Delta B=0$. For $E\gg m$ it is a small effect, $\mathcal R_0\simeq m^2/4E^2$, consistent with the $m^2/E^2$ scaling found in~\cite{Khoze:2026ueo}, and it vanishes in the massless limit. The electric charge of the dyon changes $\mathcal R$ by a factor that is different for particles and antiparticles; to first order in the Coulomb parameter, $\mathcal R\simeq\mathcal R_0\,(1+2\pi \kappa)$.

For the catalysis to complete the outgoing states grouped in $\TS$ would have to make it out of the core of the monopole into asymptotic states. We neglect the effect of the Coulomb potential on these outgoing states, which is a good approximation when they are relativistic. Their fate is determined by the SM mass scales: the twisted state $\TS$ decays at $r\gtrsim1/m_{SM}$ and only a fraction of the events, the branching ratio $\mathrm{br}_{B+L}\leq1/2$ of the $(B+L)$-violating channel, ends in a baryon-number-violating final state~\cite{Khoze:2026ueo}. This is at most an order-one reduction of the asymmetry and is absorbed in the coefficient $A$ below. The outcome with $\Delta B=0$ thus arises in two ways, by reflection before the fermion reaches the core and by the decay of $\TS$ into the helicity-flipped state; only the first depends on the charge of the dyon.

In terms of the amplitude $\mathcal M_0$ that saturates $s$-wave unitarity, $\sigma_0=\pi/p^2$, we have
\begin{align}
    |\mathcal M_{\psi_L+M \to \TS+M}|^2&=\mathcal T(\psi)\,|\mathcal M_0|^2,\nonumber\\
    |\mathcal M_{\bar\psi_R+M \to  \TS_{CP}+M}|^2&=\mathcal T(\bar\psi)\,|\mathcal M_0|^2,
\end{align}
where $\mathcal T(\bar\psi)$ is obtained from $\mathcal T(\psi)$ by $\kappa\to-\kappa$. Their difference is $\Delta_{CP}\,|\mathcal M_0|^2$ with
\begin{align}
    \Delta_{CP}&\equiv\mathcal T(\psi)-\mathcal T(\bar\psi)\nonumber\\&=-2\, \frac{\sinh(\pi \kappa[1-v]/v)}{\sinh(\pi \kappa[1+v]/v)}\,\sinh(2\pi \kappa).\label{eq:DeltaCP}
\end{align}
To first order in the Coulomb parameter,
\begin{equation}
    \Delta_{CP}\simeq-4\pi \kappa\,\frac{1-v}{1+v}=2\,\alpha\,Q_{\rm em}\,g_M\,\theta\,\frac{1-v}{1+v}\,.\label{eq:DeltaCPlin}
\end{equation}
The asymmetry is linear in $\theta_{\rm em}$, at most of the order of a few per cent, and vanishes in the massless limit $v\to1$. For the monopole of sec.~\ref{sec:Bviol} in particular one has $g_MQ_{\textrm{em}}=Q_{\textrm{em}}$.
\subsection{C violation}\label{sec:Cviol}
\begin{figure}[h]
\centering
\begin{tikzpicture}[
    fermion/.style={-{Stealth[length=1.6mm]},thick},
    core/.style={circle,draw,thick,minimum size=3.5mm,inner sep=0pt},
    cp/.style={<->,blue,thick},
    pt/.style={<->,red,thick},
    every node/.style={font=\small}
]
%(a)
\begin{scope}[shift={(0,0)}]
\node at (0,0.95) {\textbf{$(a)$}};
\draw[fermion] (-1.4,0.85) -- (-0.10,0.05);
\draw[fermion] (0.10,0.05) -- (1.4,0.85);
\node[core] at (0,0) {};
\node at (-0.9,0.85) {$\psi_L$};
\node at (0.9,0.85) {$\TS$};
\node at (0,-0.35) {$M$};
\end{scope}
%(b)
\begin{scope}[shift={(4.2,0)}]
\node at (0,0.95) {\textbf{$(b)$}};
\draw[fermion] (-1.4,0.85) -- (-0.10,0.05);
\draw[fermion] (0.10,0.05) -- (1.4,0.85);
\node[core] at (0,0) {};
\node at (-0.9,0.85) {$\bar\psi_R$};
\node at (0.9,0.85) {$\TS_{CP}$};
\node at (0,-0.35) {$M$};
\end{scope}
%(c)
\begin{scope}[shift={(0,-3.5)}]
\node at (0,0.95) {\textbf{$(c)$}};
\draw[fermion] (-1.4,0.85) -- (-0.10,0.05);
\draw[fermion] (0.10,0.05) -- (1.4,0.85);
\node[core] at (0,0) {};
\node at (-0.9,0.85) {$\TS_P$};
\node at (0.9,0.85) {$\psi_R$};
\node at (0,-0.35) {$M$};
\end{scope}
%(d)
\begin{scope}[shift={(4.2,-3.5)}]
\node at (0,0.95) {\textbf{$(d)$}};
\draw[fermion] (-1.4,0.85) -- (-0.10,0.05);
\draw[fermion] (0.10,0.05) -- (1.4,0.85);
\node[core] at (0,0) {};
\node at (-0.9,0.85) {$\TS_C$};
\node at (0.9,0.85) {$\bar\psi_L$};
\node at (0,-0.35) {$M$};
\end{scope}
%CP
\draw[cp] (1,0) -- (3,0)
    node[midway,above,blue] {$CP$};

\draw[cp] (1,-3.5) -- (3,-3.5)
    node[midway,above,blue] {$CP$};
%PT
\draw[pt] (0,-0.65) -- (0,-2.15)
    node[midway,left,red] {$PT$};

\draw[pt] (4.2,-0.65) -- (4.2,-2.15)
    node[midway,right,red] {$PT$};
\end{tikzpicture}
\caption{The four fermion--monopole scattering processes contributing to baryon asymmetry, with their $CP$ and $PT$ transformations on the fermion sector $\psi,\TS$ indicated.}
\label{fig:fermion-monopole-scattering}
\end{figure}
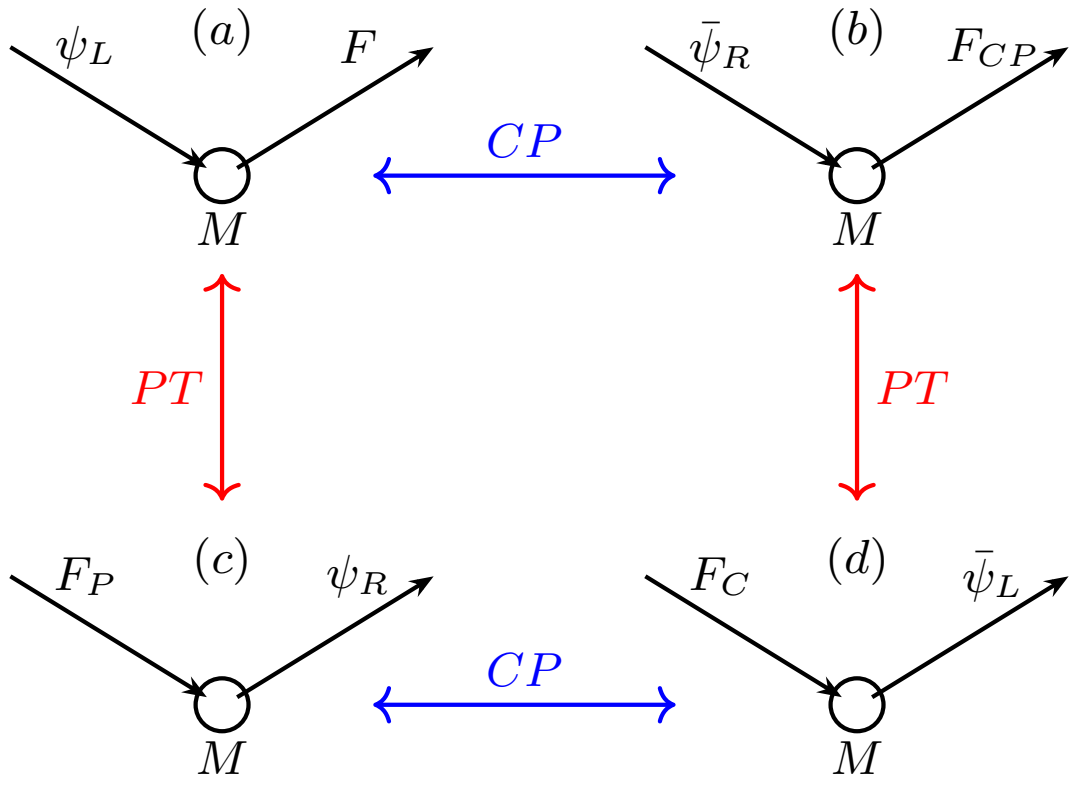

In this way one achieves $CP$ violation in the fermion sector, yet by itself it is not enough: we also need $PT$ or $C$ violation for a net asymmetry.
The processes that contribute to the asymmetry are
\begin{subequations}\label{eq:abcd}
\begin{align}
      \psi_L+M &\to \TS+M\,: & &+\Delta B\,, & &1, \label{eq:proc-a}\\
      \bar\psi_R+M &\to \TS_{CP} +M\,: & &-\Delta B\,, & &\Delta_{CP}, \label{eq:proc-b}\\
      \TS_{P}+M &\to \psi_R+M\,: & &-\Delta B\,, & &\Delta_{C}, \label{eq:proc-c}\\
      \TS_{C}+M &\to \bar\psi_L+M\,: & &+\Delta B\,, & &\Delta_{CP},\ \Delta_{C}. \label{eq:proc-d}
\end{align}
\end{subequations}
Here $M$ is the same dyon in all four processes: as in section~\ref{sec:CPviol}, the $CP$ and $PT$ transformations are applied to the fermion sector only. The first entry on the right of each process is the change in baryon number it produces, in terms of $\Delta B$ of~\eqref{eq:prim}. The second entry names the effect that makes its rate differ from that of the reference process~\eqref{eq:proc-a}: for~\eqref{eq:proc-b} it is the $CP$-violating difference in Coulomb transmission, $\Delta_{CP}$ of~\eqref{eq:DeltaCP}; for~\eqref{eq:proc-c} it is the $C$-violating correction from the weak interactions, $\Delta_C=O(\alpha_{ew})$, introduced in~\eqref{eq:DeltaC} below; and for~\eqref{eq:proc-d} both are present.
The first two processes we have considered, while the latter two are obtained from the former by a $PT$ transformation which via $CPT$ is related to $C$, see Fig.~\ref{fig:fermion-monopole-scattering}.

The need for $C$ violation can be seen as follows. The plasma contains dyons $M_{g_M,q_M}$ and anti-dyons $M_{-g_M,-q_M}$ in equal numbers. Consider the $C$ conjugates of the fermion states in the processes~\eqref{eq:proc-a} and~\eqref{eq:proc-b}, i.e. $\bar\psi_L$ and $\psi_R$, incoming on the anti-dyon. The product of the charges of the fermion and the dyon is the same as in the original processes, while the change in baryon number is opposite. If $C$, acting on the fermion sector, were a symmetry, the asymmetry generated on anti-dyons would therefore cancel the one generated on dyons. By $CPT$, which maps the anti-dyon back to the dyon, the amplitudes of these two anti-dyon processes are equal to those of~\eqref{eq:proc-c} and~\eqref{eq:proc-d}. In particular, the Coulomb factors of~\eqref{eq:proc-c} and~\eqref{eq:proc-d} are the same as those of~\eqref{eq:proc-a} and~\eqref{eq:proc-b}. The net asymmetry is thus controlled by the difference between the pair~\eqref{eq:proc-a},~\eqref{eq:proc-b} and the pair~\eqref{eq:proc-c},~\eqref{eq:proc-d}. The violation of $C$ is provided by the weak interactions, as noted in~\cite{Brennan:2024sth}, through corrections to the leading-order scattering.

Consideration of the full set of possible processes leads us to define the double difference, in general terms for $i$ incoming and $j$ outgoing states
\begin{align}
    &|\mathcal M_{i+M\to j+M}|^2-|\mathcal M_{i_{CP}+M\to j_{CP}+M}|^2\nonumber\\
    -&(|\mathcal M_{j_P+M \to i_{P}+M}|^2-|\mathcal M_{j_{C}+M\to i_{C}+M}|^2)\nonumber\\
    \equiv &\, \Delta_C \Delta_{CP}|\mathcal M_0|^2.\label{eq:double}
\end{align}
Here $i_{CP}$, $j_P$ and $j_C$ denote the $CP$-, $P$- and $C$-transformed states, and $\mathcal M_0$ is the unitarity-saturating amplitude introduced above. The $C$-violating factor arises at the loop level from the weak interactions,
\begin{align}
    \Delta_C=& \,\frac{\alpha_{ew}}{4\pi}A, \label{eq:DeltaC}
\end{align}
where $\alpha_{ew}$ is the weak coupling and $A\le O(1)$ is a coefficient that depends on the kinematics. It is further suppressed below the weak scale~\cite{Brennan:2024sth}.

%%%%%%%%%%%%%%%%%%%%%%%%%%%%%%%%%%%%%%%%%%%%%%
\subsection{Equilibrium condition}\label{sec:equil}

The dyons are assumed to be much heavier than all other particles, and to have a constant comoving abundance, as appropriate for a relic. They are therefore out of equilibrium. However, they act only as catalysts: a dyon emerges unchanged from each scattering, so that its effect in Boltzmann's equation is fully captured by the rates for the fermions, multiplied by a common factor of the monopole abundance. The cancellation of the asymmetry in equilibrium follows from unitarity once all initial and final states are summed over, and it is not affected by an overall factor multiplying the rates.

To fully justify this argument  let us review the standard proof of the cancellation of the generation of a baryon asymmetry in equilibrium~\cite{Kolb:1979qa}. This proof is formulated with $CPT$ invariance and unitarity, both of which apply to our case. We use Boltzmann statistics (the inclusion of Pauli blocking does not change the result) and neglect the recoil of the dyon. The sum over final states $j$ runs over the asymptotic states into which $\TS$ decays. The asymmetry generation reads
\begin{align}
    \frac{1}{a^3}\frac{d}{dt}a^3n_B=\sum_{i,j}\int d\Pi\, (B_j-B_i)f_i|\mathcal M_{i\to j}|^2,\label{eq:asymgen}
\end{align}
where $B_x$ is the baryon charge of state $x$, $n_B$ is the difference in abundances of baryons and anti-baryons, and in this form the sum runs over all possible interactions both baryon violating and preserving. Next, we rewrite~\eqref{eq:asymgen} as the sum of two identical halves, each again running over all states, and in the second half we relabel the states that are summed over by a discrete transformation. In our case we use $PT$ acting on $i,j$ and write
\begin{align}
    \frac{1}{a^3}\frac{d}{dt}a^3n_B&=\frac12\sum_{i,j}\int d\Pi\, d\Pi_M\, (B_j-B_i)\nonumber\\
    &\quad\times f_if_M\,|\mathcal M_{i+M\to j+M}|^2\nonumber\\
    &-\frac12\sum_{i,j}\int d\Pi\, d\Pi_M\, (B_j-B_i)\nonumber\\
    &\quad\times f_jf_M\,|\mathcal M_{j_P+M \to M+i_P }|^2.\label{eq:split}
    \end{align}
    The distribution function for monopoles, i.e. cold relics, can be approximated to a Dirac delta in momentum so that the integral over their phase returns their abundance, $n_M=2m_M\int d\Pi_M f_M$, with $m_M$ the monopole mass. The same holds for anti-dyons, and $n_M$ denotes the abundance of dyons and anti-dyons together. The right-hand side becomes
\begin{align}
    &\frac{ n_M}{4m_M}\sum_{i,j}\int d\Pi\, (B_j-B_i)f_i|{\mathcal M}_{i+M\to j+M}|^2\nonumber\\
    -&\frac{ n_M}{4m_M}\sum_{i,j}\int d\Pi\, (B_j-B_i)f_j|\mathcal M_{j_P+M \to M+i_P }|^2,
\end{align}
 where $i_P$ is the parity flipped state. The presence of dyons can therefore be factored out and indeed absorbed into the couplings, as is the case for a catalyst.
Next select the term proportional to say $B_i$ and perform the sum over final states first as
\begin{align}
    \sum_i B_i\sum_j \int d\Pi\, \big(&f_i|\mathcal M_{i+M\to j+M}|^2\nonumber\\
    -&f_j|\mathcal M_{j_P+M \to M+i_P} |^2\big).
\end{align}
In equilibrium all species have the same distribution, and energy conservation, encoded in $d\Pi$, makes the products of the distributions in the initial and final states equal, so $f_i=f_j$, and this term would cancel provided
\begin{align}
    &\sum_j\int d\Pi_j\, |\mathcal M_{i+M\to j+M}|^2\nonumber\\
    =& \sum_{j_P}\int d\Pi_{j_P}\,|\mathcal M_{j_P+M \to M+i_P }|^2.\label{eq:cancel}
\end{align}
The standard derivation splits the sum in Eq.~\eqref{eq:asymgen} into a process and its $CP$ conjugate, and then applies $CPT$ to the second sum, so that the condition in Eq.~\eqref{eq:cancel} has $i$ in place of $i_P$. The $CP$ conjugate of a dyon does not exist for a generic electric charge, as explained in section~\ref{sec:CPviol}, so we instead split the sum using the $PT$ conjugate, acting on the fermion sector.\footnote{One can also split the sum using the $CP$ conjugate of the fermion sector only, which leads to the same result.} Here, as in the standard derivation, this is a change of summation variables and does not assume that $PT$ is a symmetry.
The unitarity condition can be best understood in matrix form
\begin{equation}
\sum_j |S_{ji}|^2=1\,,\qquad
\sum_j |S_{ij}|^2=1. \label{eq:Unit}
\end{equation}
That is, for the first term above, the probabilities to transition from $i\to j$ summed over all states $j$ adds up to one, for the second term, the probabilities to transition from $j\to i$ summed over all initial states $j$ does also add up to one. It remains then to assess what difference it makes that $i_P\neq i$. The answer is none: unitarity, Eq.~\eqref{eq:Unit}, holds for every state, so the probabilities summed over all final states add up to one for $i_P$ just as they do for $i$. The cancellation thus follows from unitarity alone; the discrete symmetry only serves to organise the sum.

 To put this up against the previous section, indeed individual channels and their conjugates will have different amplitudes, due to either a Coulomb barrier or loop corrections, yet in Boltzmann's equations the equilibrium limit involves a sum over all channels and in that sum deficits in one channel are made up in another to give the final required probability of one.

In equilibrium therefore no asymmetry is generated. When one species $\psi$ departs from equilibrium while the others remain thermal, the terms with $\psi$ in the initial state no longer cancel against the rest. Keeping the processes~\eqref{eq:abcd} and their images on the anti-dyon, and using the double difference~\eqref{eq:double}, the source is
\begin{align}
    \frac{1}{a^3}\frac{d}{dt} a^3n_{\Delta B}= \langle\Delta_C\Delta_{CP} \sigma v\rangle\, n_M\left( n_\psi-n^{\rm eq}_\psi\right),\label{eq:source}
\end{align}
up to a factor of order one from $|\Delta B|$ and assuming small departure from equilibrium so that the effect is linear. Here $n_\psi$ is the number density of the fermion $\psi$. This source encodes all three Sakharov conditions.

\section{Estimate}\label{sec:estimate}

We assume the monopoles were produced at some early time and froze out into a relic abundance $n_M(T)$ by the time they act on the primordial plasma. We consider the period between EWSB and the QCD transition, during radiation domination: before EWSB the fermions are massless and $\Delta_{CP}$ vanishes while sphaleron effects wash away any asymmetry with $B-L=0$, and after the QCD transition the quarks are confined. Within this period only a heavy quark, with mass $m\gtrsim T$, contributes. For a relativistic fermion $\Delta_{CP}$ is suppressed by $(1-v)/(1+v)\simeq m^2/4E^2$, see Eq.~\eqref{eq:DeltaCPlin}, and a light species does not depart from equilibrium. We therefore take $\psi$ to be a heavy quark of mass $m$, assuming that the heavy quarks scatter on the monopole in the same way as the fermions of Table~\ref{tab:1}.

\subsection{Asymmetry generation in the primordial plasma}\label{sec:freeze}

With $x=m/T$, the Boltzmann equation~\eqref{eq:source} can be recast into
\begin{align}
    \frac{dY_{\Delta B}}{d\log x}=\frac{\langle\Delta_C\Delta_{CP}\,\sigma v\rangle\, Y_{M}}{H} \left( n_\psi-n^{\rm eq}_\psi\right),\label{eq:BoltzT}
\end{align}
with $Y_i=n_i/s$ and $s$ the entropy density. We assume a Boltzmann distribution and use the cross-section $\sigma=\pi/p^2$ of section~\ref{sec:Bviol}, so that
\begin{align}
    n^{\rm eq}_\psi\langle \Delta_C\Delta_{CP}\,\sigma v\rangle &=\int\! \frac{d^3p}{(2\pi)^3}\, e^{-E/T}\,\Delta_C\Delta_{CP}\, v\,\frac{\pi}{\vec p^{\,2}}\nonumber\\
    &\equiv\langle\Delta\rangle\, n^{\rm eq}_\psi\langle \sigma v\rangle\nonumber,\\
    n^{\rm eq}_\psi\langle \sigma v\rangle&=\frac{m}{2\pi}\int_0^1\! dv\, \frac{v\, e^{-x/\sqrt{1-v^2}}}{(1-v^2)^{3/2}}=\frac{T\,e^{-m/T}}{2\pi},\label{eq:thermal}
\end{align}
where the average $\langle\Delta\rangle$ is a function of $x$, given in Eq.~\eqref{eq:Deltaav} below for the relevant non-relativistic regime.

To estimate the departure of $n_\psi$ from equilibrium, one can use a linearised form of its Boltzmann equation
\begin{align}
    \frac{1}{a^3}\frac{d}{dt} a^3 n_\psi&=-\Gamma_{\rm rel}\,\big(n_\psi-n^{\rm eq}_\psi\big)\,,\nonumber\\ \Gamma_{\rm rel}&=\Gamma_D+2\,n^{\rm eq}_\psi\langle\sigma_{SM}v\rangle\,,
\end{align}
where below temperatures $T\sim m$ the equilibrium abundance $n^{\rm eq}_\psi=(mT/2\pi)^{3/2}e^{-m/T}$ is not an exact solution of the above; substituting this abundance on the left-hand side gives
\begin{equation}
    n_\psi-n^{\rm eq}_\psi\simeq\Big(x-\frac32\Big)\frac{H}{\Gamma_{\rm rel}}\,n^{\rm eq}_\psi\,.\label{eq:lag}
\end{equation}
For the SM species we are concerned with, $\Gamma_{\rm rel}\gg H$ and this departure from equilibrium is small, yet it contributes to the generation of asymmetry starting at $x\sim1$. This result in Eq.~\eqref{eq:BoltzT} leads to
\begin{equation}
    \frac{dY_{\Delta B}}{d\log x}=Y_M\,\langle\Delta(x)\rangle\Big(x-\frac32\Big)\frac{n^{\rm eq}_\psi\langle\sigma v\rangle}{\Gamma_{\rm rel}}\,.
\end{equation}
The Hubble rate has dropped out, as discussed in section~\ref{sec:result}. The generation is proportional to $Y_M$, to the $CP$ and $C$ violation, and to the ratio of the rate of interaction of a given monopole, $n^{\rm eq}_\psi\langle\sigma v\rangle$, to the rate of interaction of SM particles. Since the monopole cross-section saturates unitarity while the SM interactions are perturbative, one can expect an enhancement from the ratio of rates by inverse powers of the SM couplings, $1/\alpha_s^2$ when $\Gamma_{\rm rel}$ is dominated by annihilations, yet, as we have seen, the violation of $CP$ and $C$ introduces at least a factor of $\alpha_{ew}$. It is therefore $Y_M$ that dominates the estimate, and the experimental bounds on the monopole abundance discussed in section~\ref{sec:result} preclude the generation of the measured asymmetry, $Y_B\simeq9\times10^{-11}$.

Let us, however, give a more quantitative estimate. In the non-relativistic regime one has
\begin{equation}
    \langle\sigma v\rangle=\frac{\sqrt{2\pi x}}{m^2}\,,\label{eq:sigv}
\end{equation}
and the normalised average of the asymmetry is
\begin{equation}
    \langle \Delta(x)\rangle =x\int_0^1\! dv\, \frac{v\, e^{x(1-1/\sqrt{1-v^2})}}{(1-v^2)^{3/2}}\,\Delta_C\Delta_{CP}(v)\,.\label{eq:Deltaav}
\end{equation}

For the bottom and charm quarks, annihilations dominate $\Gamma_{\rm rel}$ over the range of interest, and
\begin{align}
    \frac{dY_{\Delta B}}{d\log x}&=Y_M\,\langle\Delta(x)\rangle\Big(x-\frac32\Big)\frac{\langle\sigma v\rangle(x)}{2\langle\sigma_{SM}v\rangle}.
\end{align}
The leading implicit $x$ dependence above comes from $\langle \sigma v\rangle$ in eq.~\eqref{eq:sigv}; taking $\langle\Delta\rangle\sim \Delta_C \Delta_{CP}$  and $\langle\sigma_{SM}v\rangle\sim\pi\alpha_s^2/m^2$, the solution to the differential equation gives the yield
\begin{align}
    Y_{\Delta B}&\simeq Y_M\,\frac{\Delta_C\Delta_{CP}}{\alpha_s^2}\,\left(\frac{\sqrt{2}\;x_f^{3/2}}{3\sqrt{\pi}}\right)\,,
\end{align}
where $x_f=m/T_f$ and $T_f$ is the temperature at which the process ends, the QCD transition or the point at which decays take over. 
For charm and bottom one has $x_f\sim10$ and $x_f\sim30$ respectively, and the factor in parentheses above is $O(10\text{--}10^2)$.
%\begin{align}
%    Y_{\Delta B}\sim&\, Y_M\,\frac{\alpha_{ew}}{\alpha_s^2}\,A\,\Delta_{CP}\times O(\ra{10\text{--}10^2})\nonumber\\
%    \sim &\, Y_M\,\frac{\alpha_{ew}\alpha\,\theta}{\alpha_s^2}\times O(\ra{10\text{--}10^2})\,,
%\end{align}
%\bl{where in the second line we have set $A\to1$ and used $\Delta_{CP}\sim\alpha\theta$ from Eq.~\eqref{eq:DeltaCPlin}.}

For the top quark decays dominate, $\Gamma_{\rm rel}\simeq\Gamma_t$, the integrand is cut off by $e^{-x}$ from eq.~\eqref{eq:thermal} so that the yield is dominated by production at $x\sim 1$ and the asymmetry reads 
\begin{align}
    Y_{\Delta B}&%\sim Y_M\,\Delta_C\Delta_{CP}\,\frac{m_t}{2\pi\Gamma_t}\times O(\ra{10^{-2}})\nonumber\\ & 
    \sim Y_M\,\Delta_C\Delta_{CP}\,\frac{m_t}{2\pi\Gamma_t}I,\\
    %\sim Y_M\,\alpha_{ew}\,A\,\Delta_{CP}\times O(\ra{1})\,.
    I&\equiv \int_{x_0}^{\infty}dx\frac{x-3/2}{x^2}e^{-x},
\end{align}
where the integral $I$ ranges from $-0.4$ to $0.03$ changing our integration limit from $x_0=1/2$ to $x_0=3/2$. The reason we vary the integration limits in this case is to assess the uncertainty; as opposed to the annihilation case where the integral is dominated by late times ($x\gg 1$) where the non-relativistic approximation applies, here instead $x\sim 1$ is the relevant region where the non-relativistic approximation is only qualitative.

Both results have a mild enhancement coming from the ratio of monopole cross section to a standard model process and the duration of production, yet a suppression of the same order comes from $\Delta_C\Delta_{CP}$ so that the order of magnitude for asymmetry generation is $ Y_B\sim Y_M$ as anticipated. One can collect both results as
\begin{align}
    Y_{\Delta B}&=c Y_M \frac{\Delta_C\Delta_{CP}}{\alpha_s^2} \,,
&
c&=\left\{\begin{array}{cc}
        \dfrac{\sqrt{2}x_f^{3/2}}{3\sqrt{\pi}} &  \textrm{annihilation},\\
       \dfrac{\alpha_s^2m_t I}{2\pi\Gamma_t}  & \textrm{decay}.
    \end{array}\right.\label{eq:estboth}
\end{align}

\subsection{Discussion}\label{sec:result}

The estimate for asymmetry generation is
\begin{equation}
    Y_{\Delta B}\sim c\;Y_M\,\frac{\alpha_{ew}\alpha\theta}{4\pi\alpha_s^2},\label{eq:result}
\end{equation}
with $c$ given in eq.~\eqref{eq:estboth}, $\Delta_{CP}$ approximated to $\alpha \theta$ following eq.~\eqref{eq:DeltaCPlin}, and conservatively taking $A\to 1$ in $\Delta_C$ which overestimates the asymmetry at temperatures below the weak scale.
In this form the estimate displays the required violation of $C$ in $\alpha_{ew}$ and of $CP$ in $\alpha \theta$, while baryon-number violation with a unitarity-saturating cross-section enters through its ratio to a SM cross-section of order $\alpha_s^2$. The numerical coefficient $c$ is at most of order $10^2$, an enhancement due to the length of the period over which the asymmetry is generated for the $b$ and $c$ quarks.

The Sakharov condition that is not manifest in the estimate of Eq.~\eqref{eq:result} is the departure from equilibrium. A monopole is a catalyst, and in a Hubble time it scatters a number of fermions of order $T/H\sim M_{\rm Pl}/T$. If the plasma were far from equilibrium this large number would multiply the asymmetry generated per monopole. Instead, the departure from equilibrium of the heavy quarks is itself of order $H$ divided by a SM rate, see section~\ref{sec:freeze}, and the enhancement cancels.

Considering all different factors that come into the estimate one finds that asymmetry production is bounded by the monopole abundance. The observed value is $Y_B\simeq9\times10^{-11}$, so that dyon catalysis would require a monopole abundance of at least the order of magnitude of baryons. This is excluded by many orders of magnitude. Bounds on the monopole flux give $n_M/n_\gamma\lesssim10^{-25}$~\cite{Preskill:1979zi,Lazarides:1980tf}, that is $Y_M\lesssim10^{-26}$. %Independently of flux searches, the requirement that monopoles do not overclose the universe gives $m_MY_M\lesssim$ \ra{$4\times10^{-10}$~GeV}, \bl{which excludes $Y_M\gtrsim10^{-12}$ for any monopole heavier than a few hundred GeV.}

Our conclusion differs from that of~\cite{Brennan:2024sth}, where a baryon asymmetry of the observed size was obtained. The source term used there is proportional to the equilibrium density of the fermions, multiplied by the difference between the thermally averaged cross-sections of the $\Delta B>0$ and $\Delta B<0$ processes, and it does not vanish when the fermions are in thermal equilibrium. The departure from equilibrium is attributed to the monopoles, whose abundance is not thermal and whose scattering rate on the plasma is below the Hubble rate. As shown in section~\ref{sec:equil}, this is not sufficient. The monopole is a catalyst and its abundance enters the rate only as an overall factor. For fermions in equilibrium, unitarity of the $S$-matrix in the background of the monopole ensures that the asymmetries of the individual channels cancel in the sum over all initial and final states, to all orders in the interactions. A slow rate of baryon-number violation means that the monopoles do not erase an asymmetry that is already present, but it does not make them a source of one. The source must be proportional to the departure of the fermions from equilibrium, which is smaller than their equilibrium density by a factor of order $H/\Gamma_{\rm rel}$, with $\Gamma_{\rm rel}$ the SM rate of section~\ref{sec:freeze}. This is the same factor that cancels the enhancement discussed above, and it reduces the asymmetry of~\cite{Brennan:2024sth} to at most the order of the monopole abundance. The argument does not depend on the origin of the $CP$ violation or on the number of fermions in the initial state, and therefore applies equally to $\theta_{\rm em}$ and to the angle considered in~\cite{Brennan:2024sth}.

\section{Conclusions}\label{sec:concl}

We have examined whether the scattering of SM fermions on dyons can generate the baryon asymmetry of the universe. While the Sakharov conditions are met qualitatively, they are not met quantitatively, and this mechanism is unable to explain the measured baryon asymmetry.

Baryon number is violated in the lowest partial wave with unitarity-saturating probability, by the Callan--Rubakov effect. $CP$ is violated by $\theta_{\rm em}$, which gives the monopole an electric charge and produces different reflection for massive fermions and anti-fermions via its Coulomb potential, and $C$ is violated by the weak interactions. %; the resulting asymmetry $\Delta_{CP}$ is linear in $\theta_{\rm em}$ and at most of the order of a few per cent. Since dyons and anti-dyons contribute with opposite signs, a net effect also requires the violation of $C$, which is provided by the weak interactions.
The third condition is not met to a sufficient degree. The monopole is a catalyst, and for fermions in thermal equilibrium the unitarity of the $S$-matrix in its background ensures that the asymmetries of the individual channels cancel, whatever the abundance of monopoles. The asymmetry is therefore proportional to the departure of the fermions from equilibrium. For the heavy quarks between electroweak symmetry breaking and the QCD transition this departure is of the order of the Hubble rate divided by a SM rate, which cancels the large number of scatterings on each monopole. The generated asymmetry is then at most of the order of the monopole abundance, many orders of magnitude below the observed value.

This conclusion does not depend on the origin of the $CP$ violation. It differs from that of~\cite{Brennan:2024sth}, where the source of the asymmetry was taken to be proportional to the equilibrium density of the fermions. A baryon asymmetry from monopole catalysis would require fermions far from equilibrium at the time of the scattering, which the SM plasma after the electroweak crossover does not provide.

The mechanism thus falls short of explaining the baryon asymmetry because the fermions that scatter on the dyons stay too close to thermal equilibrium. This suggests looking for extensions of the framework in which the departure from equilibrium is supplied by a different source. A natural candidate is a first-order phase transition in an extension of the SM, during which the plasma is driven out of equilibrium in the vicinity of the expanding bubble walls. Whether dyon catalysis in such a background can generate the observed asymmetry for an allowed abundance of monopoles is left for future work.

\begin{acknowledgments}
This work was supported by the STFC under IPPP Consolidated
and National Centre grants UKRI4227 and UKRI4534.
\end{acknowledgments}

\bibliography{apssamp}% Produces the bibliography via BibTeX.

\end{document}